\documentclass[
    aps,
    prx,
    reprint,
    superscriptaddress,
    longbibliography,
    floatfix,
]{revtex4-2}

\usepackage{amsmath}
\usepackage{mathtools}
\usepackage{braket}
\usepackage{footnote}
\usepackage{lipsum}
\usepackage{makecell}
\makesavenoteenv{table}
\usepackage[version=4]{mhchem}
\usepackage{nicefrac}
\usepackage{orcidlink}
\usepackage{ragged2e}
\usepackage{placeins}
\usepackage{siunitx}
\usepackage{longtable}
\usepackage{orcidlink}
\usepackage{etoolbox}
\usepackage{graphicx}
\usepackage{miller}
\usepackage{placeins}
\usepackage[version=4]{mhchem}

\usepackage{hyperref}
\hypersetup{
    colorlinks=true,
    linkcolor=blue,
    urlcolor=magenta,      
    citecolor=cyan,
    }

\newcommand{\refsub}[2]{\hyperref[#1]{\ref*{#1}(#2)}}
\newcommand{\s}[1]{\mathrm{#1}}

\newcommand{\Fujitsu}{Quantum Laboratory, Fujitsu Limited, 10-1 Morinosato-Wakamiya, Atsugi, Kanagawa 243-0197, Japan}
\newcommand{\QutechKavli}{QuTech and Kavli Institute of Nanoscience, Delft University of Technology, 2628 CJ Delft, The Netherlands}
\newcommand{\QMunicate}{QMunicate GmbH, Lichtenbergstraße 8, 85748 Garching bei München, Germany}
\newcommand{\DelftNetworks}{Delft Networks B.V., Delft 2628 CJ, The Netherlands}

\begin{document}

\title{
Strain Tuning of Diamond Group-IV Color Centers Coherently Coupled to Nanophotonic Cavities
}

\author{Leonardo G. C. Wienhoven\orcidlink{0009-0009-7745-3765}}
\affiliation{\QutechKavli}

\author{Leanne Oosterlaan\orcidlink{0009-0005-3126-2411}}
\altaffiliation[Present address: ]{\DelftNetworks}
\affiliation{\QutechKavli}

\author{Daniel Bedialauneta Rodriguez\orcidlink{0009-0000-3634-070X}}
\affiliation{\QutechKavli}

\author{Tetsuro Ishiguro\orcidlink{0009-0005-4409-244X}}
\affiliation{\QutechKavli}
\affiliation{\Fujitsu}

\author{Yanik Herrmann\orcidlink{0000-0003-0545-7002}}
\altaffiliation[Present address: ]{\QMunicate}
\affiliation{\QutechKavli}

\author{Timo Doln{\'e}\orcidlink{0009-0000-3022-7351}}
\affiliation{\QutechKavli}

\author{Julius Fischer\orcidlink{0000-0003-2219-091X}}
\altaffiliation[Present address: ]{\DelftNetworks}
\affiliation{\QutechKavli}

\author{Niv Bharos\orcidlink{0009-0006-2698-5401}}
\affiliation{\QutechKavli}

\author{Tim Turan\orcidlink{0009-0003-9908-7985}}
\affiliation{\QutechKavli}

\author{Kenichi Kawaguchi\orcidlink{0000-0002-9301-6321}}
\affiliation{\Fujitsu}

\author{Ronald Hanson\orcidlink{0000-0001-8938-2137}}
\email{R.Hanson@tudelft.nl}
\affiliation{\QutechKavli}

\date{\today}

\begin{abstract}
    \noindent 
      Diamond group-IV color centers coherently coupled to photonic crystal cavities are promising spin-photon interfaces for quantum technologies. However, in-situ tuning of their optical frequencies remains a key challenge: efficient strain-based tuning has been demonstrated in waveguide devices, but in state-of-the-art hole-based cavities the applied strain field is spatially mismatched with the cavity mode maximum. Here, we present a micro-electromechanical system (MEMS) architecture based on overcoupled fishbone cavities in which the applied strain field overlaps with the optical cavity mode. We benchmark the performance of the design on fabricated devices containing tin-vacancy centers and demonstrate strain tuning of four coherently coupled emitters. The best-performing emitter combines a coherent cooperativity of 15(2) with a strain-tuning range of \SI{3.2(3)}{GHz}, projected to exceed \SI{12}{GHz} near pull-in. These results establish our MEMS cavity architecture as a viable platform toward scalable, cavity-enhanced diamond spin-photon interfaces.
\end{abstract}
\maketitle

\section{Introduction}
Future quantum networks that distribute entanglement between qubits in separate nodes will enable a range of applications, including secure communication, distributed quantum computing, quantum-enhanced sensing, and clock synchronization \cite{kimbleQuantumInternet2008,wehnerQuantumInternetVision2018,gottesmanLongerBaselineTelescopesUsing2012, komarQuantumNetworkClocks2014}. Spin qubits based on diamond group-IV color centers, such as the silicon-vacancy (SiV) and tin-vacancy (SnV) centers, have emerged as promising building blocks for quantum networks \cite{rufQuantumNetworksBased2021} as their inversion symmetry enables integration into nanophotonic structures while maintaining a high-quality optical interface~\cite{atatureMaterialPlatformsSpinbased2018, thieringInitioMagnetoOpticalSpectrum2018}. 

SiV centers coherently coupled to photonic crystal cavities have enabled proof-of-concept demonstrations of quantum network protocols, including memory-enhanced communication \cite{bhaskarExperimentalDemonstrationMemoryenhanced2020}, blind quantum computing \cite{weiUniversalDistributedBlind2025}, and quantum-enhanced optical interferometry \cite{stasEntanglementAssistedNonlocal2025}. The SnV center, whose larger ground-state splitting enables a significantly higher operating temperature~\cite{rosenthalMicrowaveSpinControl2023,guoMicrowaveBasedQuantumControl2023}, has also seen rapid progress in cavity integration~\cite{kurumaCouplingSingleTinvacancy2021b,rugarQuantumPhotonicInterface2021,lee_quantum_2026}, recently reaching above-unity coherent cooperativity~\cite{codreanu_aboveunity_2026}. Its suitability for quantum networks has further been demonstrated by remote entanglement generation in waveguide devices~\cite{waas_remote_2026}.

Moving beyond these pioneering efforts towards scalable quantum technologies will require precise matching of the optical transition frequency across devices. This motivates the search for an in-situ frequency tuning method to compensate for the inhomogeneous distribution of optical transition frequencies and enable active frequency stabilization. Strain tuning via micro-electromechanical systems (MEMS) offers an effective and scalable approach to provide individual, in-situ tuning of the emitter frequency. Because strain shifts the emitter's electronic energy levels, actively controlling the local strain provides direct control of its optical emission frequency \cite{meesalaStrainEngineeringSiliconvacancy2018,maitySpectralAlignmentSinglePhoton2018,brevoordLargerangeTuningStabilization2025}. Leveraging this tuning mechanism, multiple works \cite{machielseQuantumInterferenceElectromechanically2019,wanLargescaleIntegrationArtificial2020,clarkNanoelectromechanicalControlSpin2024b,brevoordLargerangeTuningStabilization2025,raniwala_full-stack_2026} have shown effective tuning of the emission frequencies of group-IV centers in nanophotonic waveguides. However, combining this tuning method with state-of-the-art nanophotonic cavities faces a major challenge: in conventional hole-based cavities, which have been central to all cavity-enhanced demonstrations of network protocols with diamond color centers to date~\cite{bhaskarExperimentalDemonstrationMemoryenhanced2020,weiUniversalDistributedBlind2025,stasEntanglementAssistedNonlocal2025}, the electromechanically actuated strain field is strongly suppressed at the optical mode maximum. The holes in these cavities interrupt the mechanical load path and force the stress and strain to concentrate near the edges of the cavity (see Appendix~\ref{sec:comp_hole_fb}). Efficient strain tuning of cavity-coupled group-IV centers has therefore remained elusive.

Here, we present a MEMS cavity architecture for strain tuning of cavity-coupled group-IV centers. We first introduce the entire device design, consisting of an overcoupled fishbone cavity that enables spatial overlap of the strain field and the cavity mode maximum. Next, we characterize the resonant wavelength and quality factor statistics of the fabricated devices at room temperature. Finally, we benchmark our device architecture at \SI{5}{\kelvin} by investigating the coherent cavity-emitter coupling and strain-tuning range of four SnV centers.

\begin{figure*}[t]
    \centering
    \includegraphics[width=\linewidth]{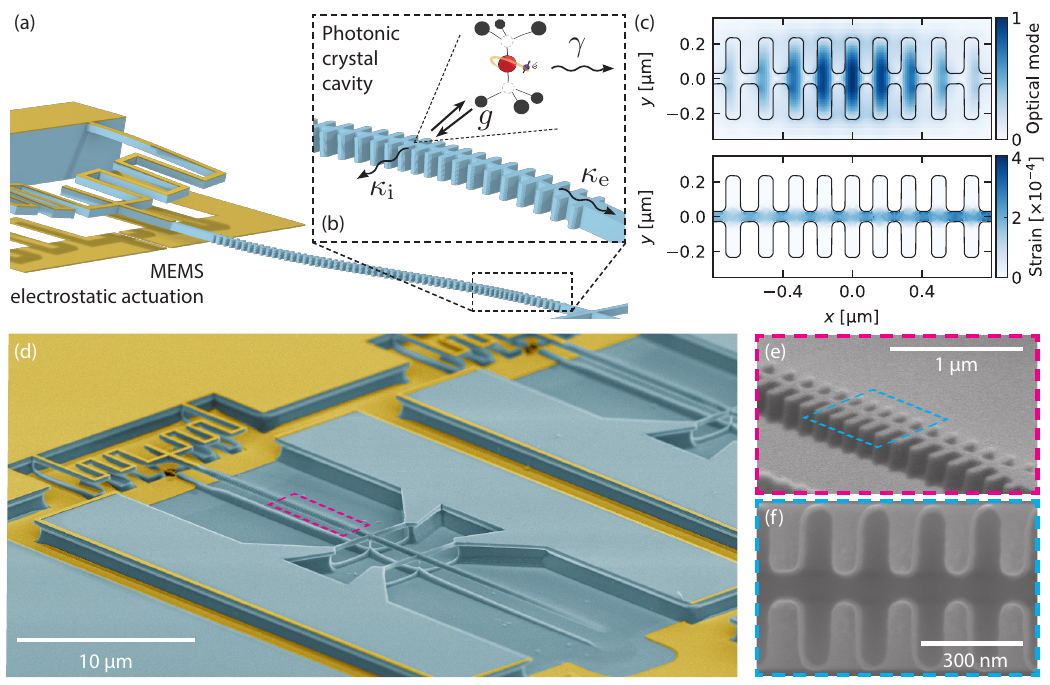}
    \caption{The micro-electromechanical system (MEMS) cavity device enabling efficient strain tuning of cavity-coupled color centers.
    \textbf{(a)} 
    A schematic of the full device. Illustrated on the left is the MEMS architecture consisting of a suspended diamond (colored blue) spring structure with thin-film electrodes on top of it and on the substrate below (colored gold), forming a capacitor. Application of a voltage over this capacitor produces an attractive electrostatic force that introduces strain in the photonic crystal cavity illustrated on the right.
    \textbf{(b)}
    A zoom-in of the cavity-emitter system, showcasing a color center incorporated into a fishbone cavity. The cavity-emitter system is described by the cavity-detuned emitter linewidth $\gamma$ (including dephasing), the cavity-emitter coupling rate $g$, and the total cavity decay rate $\kappa=\kappa_\s{i}+\kappa_\s{e}$, consisting of an internal loss rate $\kappa_\s{i}$ and an outcoupling rate of $\kappa_\s{e}$.
    \textbf{(c)} 
    Top panel: simulated optical mode $u(\mathbf{r})$ of the fishbone cavity (see Appendix~\ref{sec:comp_hole_fb}). Bottom panel: simulated axial strain field at the expected emitter depth (\SI{70}{\nano\meter}) under application of \SI{140}{\volt}. The overlapping axial strain field and cavity mode allow for simultaneous cavity-emitter coupling and strain tuning.
    \textbf{(d)} 
    False-colored (diamond in blue and electrodes in gold) scanning electron microscope (SEM) image of a full fabricated device.
    \textbf{(e)} A zoom-in of the suspended fabricated cavity device. \textbf{(f)} A top-down zoom-in of the defect region.
    }
    \label{fig:1}
\end{figure*}

\section{Device Design}
\label{sec:main-device-design}

Strain tuning of diamond color centers in nanostructures can be implemented in multiple ways, such as via piezoactuators \cite{clarkNanoelectromechanicalControlSpin2024b,raniwala_full-stack_2026} or dielectric forces \cite{unterreithmeier_universal_2009}. For monolithic diamond devices, a promising approach is to directly incorporate the MEMS as part of the diamond photonic nanostructure, as demonstrated with waveguide devices \cite{machielseQuantumInterferenceElectromechanically2019,brevoordLargerangeTuningStabilization2025}. Figure~\refsub{fig:1}{a} shows a schematic of our MEMS design. The photonic structure (in this case a nanophotonic cavity) is clamped on the right by two sets of support bars, while on the left it is connected to the bulk substrate via a ``spring''-like structure (hereafter, the spring). Thin-film electrodes on top of the spring and on the substrate below form a capacitor. Applying a bias voltage over this capacitor induces an attractive electrostatic force that pulls the spring towards the bottom substrate plane. The electrostatic actuation of the spring deforms the photonic nanostructure and predominantly induces axial (along the beam) strain.

For efficient strain tuning of an emitter in a nanostructure, the emitter should not be located between closely spaced interruptions along the axial load path, as these force the stress to redistribute around them, leaving the emitter region largely unstrained. In conventional state-of-the-art hole-based cavities, the holes interrupt this load path. The stress, and therefore the strain, concentrates near the edges of the beam, significantly reducing the strain at the optical mode maximum (see Appendix~\ref{sec:comp_hole_fb}). This challenge can be overcome by switching to a cavity design that does not interrupt the axial load path. This requirement is fulfilled by designs consisting of a narrow central beam with an externally modulated width, such as the so-called ``sawfish'' design~\cite{boppSawfishPhotonicCrystal2024,pregnolato_fabrication_2024,gokhaleFrequencyMultiplexingPurcellEnhanced2026} and the ``dinosaur'' design~ \cite{boppDinosaurPhotonicCrystal2025}. Here, we use the ``fishbone'' cavity design~\cite{timmerInPreparation,van_haagen_deep_2025}, whose geometric simplicity enables robust and reproducible fabrication. Figure~\refsub{fig:1}{b} depicts a color center coupled to the fishbone cavity integrated in the MEMS.

Our fishbone unit cell geometry is optimized via a gradient-descent-based approach to maximize the transverse-electric (TE)-like bandgap. To ensure compatibility with the diamond quasi-isotropic etch fabrication method \cite{khanalilooHighQMonolithicDiamond2015,mouradianRectangularPhotonicCrystal2017,mitchellRealizing3000002019a,kurumaCouplingSingleTinvacancy2021b,rugarQuantumPhotonicInterface2021,codreanu_aboveunity_2026}, we add a penalty term to the cost function that keeps each geometric parameter of the unit cell within predefined bounds set by fabrication constraints (details on cavity design are given in Appendix~\ref{sec:cav_design}). Next, we construct the full cavity by introducing an adiabatic tapering of the lattice constant to create a defect region, confining a TE-like mode at the zero-phonon line (ZPL) wavelength of the target emitter, here the SnV. The top panel of Fig.~\refsub{fig:1}{c} shows the resulting TE-like optical mode for the full cavity. For this cavity design, we also simulate the electromechanical response of the full MEMS, which gives the axial strain field displayed in the bottom panel of Fig.~\refsub{fig:1}{c} at an applied voltage of \SI{140}{\volt}, just below the pull-in voltage. At the optical mode maximum and expected emitter depth we reach a simulated axial strain $\varepsilon >10^{-4}$, which is in the same strain regime as current state-of-the-art waveguide-based devices \cite{machielseQuantumInterferenceElectromechanically2019,wanLargescaleIntegrationArtificial2020,clarkNanoelectromechanicalControlSpin2024b,brevoordLargerangeTuningStabilization2025,raniwala_full-stack_2026}. To make this architecture an efficient, strain-tunable spin-photon interface, the design is guided by three requirements: (i) a high coherent cooperativity $C_\s{coh}$, (ii) an overcoupled cavity, and (iii) efficient strain transfer to the emitter location.

Requirements (i) and (ii) follow from the quantum networking protocols the device should support~\cite{beukers_remote-entanglement_2024}. In emission-based entangling protocols \cite{barrettEfficientHighfidelityQuantum2005,humphreysDeterministicDeliveryRemote2018}, Purcell enhancement channels the color center emission into the cavity mode \cite{purcellSpontaneousEmissionProbabilities1946,sipahigilIntegratedDiamondNanophotonics2016}, yielding an outcoupling efficiency of coherent photons (see Appendix~\ref{sec:coh-outcoupling})
\begin{equation}
\beta_\s{e,coh} = \frac{\kappa_\s{e}}{\kappa_\s{e}+\kappa_\s{i}} \frac{C_\s{coh}}{1+C_\s{coh}},
\end{equation}
where $\kappa_\s{e}$ is the external decay rate into the collection path, $\kappa_\s{i}$ the internal decay rate describing all other loss channels, and $C_\s{coh}$ the coherent cooperativity. A high $\beta_\s{e,coh}$ thus requires both $C_\s{coh}>1$ and an overcoupled cavity, $\kappa_\s{e} > \kappa_\s{i}$. The same two conditions are required for high-fidelity spin-dependent cavity reflections, the building block of reflection-based protocols \cite{reisererCavitybasedQuantumNetworks2015,nguyenIntegratedNanophotonicQuantum2019,borregaardQuantumNetworksDeterministic2019,janitzCavityQuantumElectrodynamics2020,bhaskarExperimentalDemonstrationMemoryenhanced2020}. Both emission- and reflection-based protocols therefore impose requirements (i) and (ii).

We first consider the coherent cooperativity. Compared to conventional hole-based cavities, our fishbone cavity has a larger mode volume of $Vn^3/\lambda^3 = 1.18$, versus 0.45 \cite{codreanu_aboveunity_2026}. The larger mode volume reduces the cavity-emitter coupling rate $g \propto 1/\sqrt{V}$, and thereby the coherent cooperativity $C_\s{coh} \propto Q/V$, with $Q$ the cavity quality factor. To achieve the same coherent cooperativity, the fishbone cavity thus requires a higher quality factor than hole-based cavities. With our cavity design, we can reach simulated quality factors $>10^5$, even when including realistic sidewall angles. The maximum achievable $Q$ is thus not limited by the design itself but rather by fabrication and the required overcoupling, as discussed below. The fishbone geometry therefore does not compromise the achievable quality factor, and the reduced coupling rate is the main trade-off for enabling efficient strain tuning.

The fabrication-limited quality factor also directly affects the second requirement, overcoupling. In principle, an overcoupled cavity is designed by changing the strength of the outcoupling mirror to reach the regime $\kappa_\s{e}>\kappa_\s{i}$ while maintaining a low internal decay rate. However, in practice, the internal decay rate is often limited by fabrication-induced geometric variations, e.g., surface roughness and deviations in feature size. To obtain overcoupled cavities after device fabrication, we therefore include an anticipated fabrication-limited internal decay rate $\kappa_\s{i,fab}$, and optimize our design according to $\kappa_\s{i}=\kappa_\s{i,des}+\kappa_\s{i,fab}$, with $\kappa_\s{i,des}$ the design-limited internal decay rate. We design for $\kappa_\s{i,fab}/2\pi = 20$--$30$~GHz, guided by the
internal decay rates reported in Ref.~\cite{codreanu_aboveunity_2026} for
devices fabricated with a very similar process.

For the last requirement, we need to consider the strain distribution along the cavity. Our MEMS resembles a doubly clamped beam subject to a localized load (under voltage application). In this configuration there exists a point along the beam where the bending-induced strain vanishes, the inflection point, since the bending moment needs to change sign between the load location and the clamping point. To sketch an intuitive picture, we use Euler--Bernoulli beam theory \cite{reddi_energy_2017}, from which it follows that the bending moment $M(x)$ between these locations satisfies $d^2M(x)/d x^2=0$, resulting in a linear profile for the bending moment, $M(x)=A(x-x_\s{inf})$, with $A$ some constant and $x_\s{inf}$ the inflection point. Assuming that at the load location $x_\s{load}$ and the clamping point $x_\s{clamp}$ the beam is locally rotation-free, i.e., horizontal, we require
\begin{equation}
    0 = \int_{x_\s{load}}^{x_\s{clamp}} \frac{M(x)}{EI(x)} \, dx
      = \int_{x_\s{load}}^{x_\s{clamp}} \frac{A(x-x_\s{inf})}{EI(x)}dx,
\end{equation}
with $E$ the Young's modulus and $I(x)$ the local second moment of area of the beam. The inflection point is then located at
\begin{equation}
\label{eq:inflection}
    x_\s{inf} = \int_{x_\s{load}}^{x_\s{clamp}} \frac{x}{I(x)}dx
                \bigg/ \int_{x_\s{load}}^{x_\s{clamp}} \frac{1}{I(x)}dx,
\end{equation}
and is thus the weighted mean of the position $x$ with weights $1/I(x)$. The fishbone cavity has a smaller effective second moment of area than the waveguide sections (for our design, by roughly a factor of 3.5), making it more likely for the inflection point to occur close to the defect region of the cavity, hindering efficient strain tuning. Based on Eq.~\ref{eq:inflection}, we can shift the inflection point away from the defect region by making the waveguide section to the spring or the strong mirror of the cavity longer. As $x_\s{inf}$ is the weighted mean of $x$ weighted by $1/I(x)$, making the cavity longer shifts the inflection point away while adding less total device length compared to only making the waveguide longer. Therefore, we make the cavity strongly asymmetric by increasing the number of unit cells constituting the strong mirror, well beyond what is required for maintaining a high quality factor. In this way, the inflection point is far away from the center of the defect region, enabling efficient strain transfer to the emitter.

The final design parameters are listed in Appendix~\ref{sec:dev_design}. On the chip, we sweep both the device scaling and the number of weak mirror unit cells. The device scaling is a global scaling factor we apply to the cavity unit cell parameters to shift the resonant wavelength. Sweeping the device scaling on-chip compensates for fabrication-induced shifts and ensures that some cavities end up close to the SnV ZPL wavelength. Similarly, we sweep the number of weak mirror unit cells to be robust against variations in $\kappa_\s{i,fab}$. Fewer weak mirror cells increase the external decay rate $\kappa_\s{e}$, so some devices remain overcoupled even if $\kappa_\s{i,fab}$ is significantly larger than expected. 

We expect the designed device to reach strains comparable to those of the waveguide devices in Ref.~\cite{brevoordLargerangeTuningStabilization2025}, and thus, for the SnV, a similar tuning range. Moreover, as the design does not rely on emitter-specific properties, it can be adapted to other group-IV color centers by applying a global scaling to the cavity, provided the inflection point remains distant from the defect region. For the SiV, with its larger strain susceptibility \cite{meesalaStrainEngineeringSiliconvacancy2018}, we then expect an even larger tuning range for the same strain. While for devices fabricated via the quasi-isotropic etch method, as in this work, we expect quality factors comparable to those in Ref.~\cite{codreanu_aboveunity_2026}, the design is equally compatible with thin-film diamond processes, which have shown significantly higher quality factors \cite{dingHighQCavityInterface2024b}. Taken together, the design combines efficient strain tuning with coherent cavity-emitter coupling in a single device, applicable across group-IV color centers.

\section{Device Fabrication and Room-Temperature Characterization}
\begin{figure*}[t]
    \centering
    \includegraphics[width=\linewidth]{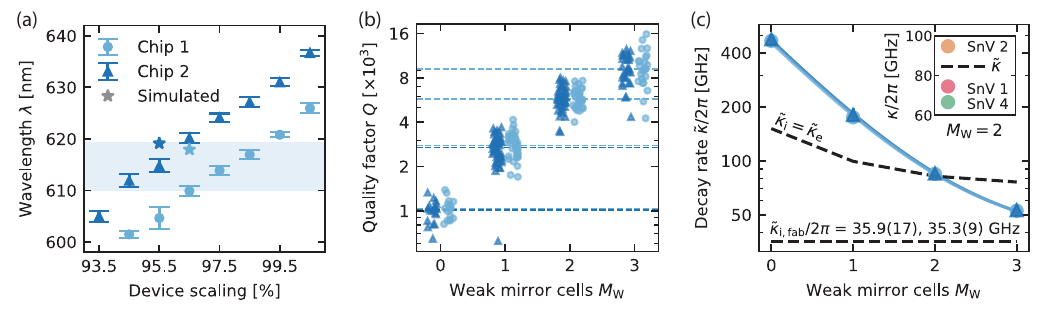}
    \caption{Fishbone cavity characterization at room temperature.
    \textbf{(a)} 
    Measured resonant wavelengths per chip as a function of device scaling. Each data point is the mean resonant wavelength of one device block consisting of six cavities. The error bars represent the standard deviation of the measured wavelengths. The blue shaded region depicts which cavities can be gas-tuned to the SnV emission wavelength.
    \textbf{(b)}
    Statistics of the measured quality factors. Each data point is one measured cavity. The dashed lines indicate the median quality factor per chip and number of weak mirror cells.
    \textbf{(c)} 
    The median cavity decay rate (extracted from (b)) plotted against the number of weak mirror cells for both chips. We fit the data with a model described by Eq. \ref{eq:kappas}, which reveals a median fabrication-limited internal decay rate of $\tilde{\kappa}_\s{i,fab}/2\pi=$ \SI{35.9(17)}{\giga\hertz} for chip 1 and \SI{35.3(9)}{\giga\hertz} for chip 2, indicated in the figure by a dashed line. The other dashed line depicts the estimated critically coupled decay rate. The inset shows specific devices with $M_\s{W}=2$ hosting SnV~1, 2, and 4, together with the median decay rate for $M_\s{W}=2$ of chip~1.
    }
    \label{fig:2}
\end{figure*}

The device fabrication consists of three main stages: SnV center creation, fabrication of the suspended diamond nanostructures, and electrode fabrication to complete the MEMS. Here we briefly summarize each step; full details are given in Appendix \ref{sec:dev_fab}. SnV centers are created in the diamond substrates via high-energy ion implantation and low-pressure, high-temperature annealing. Next, we fabricate the suspended diamond nanostructures via the quasi-isotropic etch method \cite{khanalilooHighQMonolithicDiamond2015,mouradianRectangularPhotonicCrystal2017,mitchellRealizing3000002019a,kurumaCouplingSingleTinvacancy2021b,rugarQuantumPhotonicInterface2021,codreanu_aboveunity_2026}. Lastly, bond pads and strain-tuning electrodes are fabricated via lift-off, completing the fabrication process. We have fabricated two nominally identical chips, hereafter referred to as chip~1 and chip~2.

Figure~\refsub{fig:1}{d} shows a false-colored scanning electron microscope (SEM) image of a fully fabricated device. A close-up of the suspended fishbone cavity (Fig.~\refsub{fig:1}{e}) confirms full suspension, whereas a top-down view of the cavity defect region (Fig.~\refsub{fig:1}{f}) demonstrates high-fidelity pattern transfer. The structural device yield is found to be $> 94$ \% (361/384 devices) for chip~1 and $> 99$ \% (382/384 devices) for chip~2, with the majority of broken devices caused by sample handling rather than the fabrication process itself.

Next, we characterize the fishbone cavities in a room-temperature cavity characterization setup (see Appendix~\ref{sec:rt_setup} for setup details). We probe the cavities from the top with a supercontinuum white-light laser and collect the light leaving the devices with a tapered optical fiber contact-coupled to the waveguide taper. We fit each cavity spectrum with a Lorentzian on a linear background to extract the resonant wavelength and quality factor. Each chip is divided into two halves with identical devices but different implantation doses (see Appendix~\ref{sec:dev_fab}). We characterize only the high-dose half, as this is the dose with the highest probability of finding cavity-coupled emitters, as relevant to the cryogenic experiments. From these, we further exclude visually broken devices and cavities with a device scaling that would yield resonant wavelengths outside the spectral range of our probe laser (\qtyrange{600}{700}{\nano\meter}). In total, we report here on the characterization of 115 cavities on chip~1 and 144 cavities on chip~2, all of which show a resonance. 

Figure~\refsub{fig:2}{a} shows the measured resonant wavelengths for both chip~1 and chip~2. The nominal scaling, which targets the SnV ZPL at \SI{619}{nm} for an anticipated sidewall angle of \SI{3.5}{\degree}, is \SI{96.5}{\percent}. Both chips were processed together up to the
quasi-isotropic etch, after which chip~1 was completed and characterized
first. At the nominal scaling, cavity characterization revealed resonances blue-shifted by
\SI{10}{\nano\meter} from \SI{619}{\nano\meter}. We compensated for this offset on
chip~2 by increasing the final device thickness, which accounts for the
offset between the two chips in Fig.~\refsub{fig:2}{a}. For both chips, we extract the cavity geometry and device thickness from SEM inspection and use them to simulate the expected resonant wavelengths. These simulated values, also shown in Fig.~\refsub{fig:2}{a}, agree with the measurements to within \SI{8}{\nano\meter}. We attribute the remaining offset to the sidewall angle, which varies along the device geometry and is therefore not fully captured by the simulation. The device scalings that are blue-detuned from 619 nm can be gas-tuned~\cite{codreanu_aboveunity_2026} into resonance with the SnV. Considering a cavity gas-tuning range from 610 nm to 619 nm, we identify three gas-tunable device scalings for chip~1 and two for chip~2.

Measured optical quality factors are presented in Fig.~\refsub{fig:2}{b} for both chips. We observe a strong dependence of the measured quality factors on the number of weak mirror cells $M_\s{W}$, as expected since the cavity decay rate $\kappa$ is not fully dominated by $\kappa_\s{i}$. For a given $M_\s{W}$, the median and spread in the quality factors are nearly identical for both chips, indicating good reproducibility of our design and fabrication process. 

To gain more insight into the coupling regime of the cavities, we plot the median cavity decay rates $\tilde{\kappa}$ as a function of $M_\s{W}$ for both chips in Fig.~\refsub{fig:2}{c}. Here, tildes denote quantities describing the median cavity statistics. In our simplified model to describe the median cavity statistics, we consider contributions from the external decay rate $\tilde{\kappa}_\s{e}$, the design-limited internal decay rate $\tilde{\kappa}_\s{i,des}$ (the internal loss inherent to the nominal cavity geometry), and the fabrication-limited internal decay rate $\tilde{\kappa}_\s{i,fab}$, such that $\tilde{\kappa}=\tilde{\kappa}_\s{e}+\tilde{\kappa}_\s{i,des}+\tilde{\kappa}_\s{i,fab}$. We determine the magnitude of each decay rate component from the measured data, where simulations only enter through the dimensionless quantities $\tilde{m}_\s{e}$, $\tilde{m}_\s{i}$, and $\xi$, which will be introduced shortly. The total decay rate is modeled as
\begin{equation}
    \tilde{\kappa}(M_\s{W}) =
        \tilde{\kappa}_\s{e,0} e^{-M_\s{W}/\tilde{m}_\s{e}} +
        \tilde{\kappa}_\s{i,des,0} e^{-M_\s{W}/\tilde{m}_\s{i}} +
        \tilde{\kappa}_\s{i,fab},
\end{equation}
with $\tilde{\kappa}_\s{e,0}$ and $\tilde{\kappa}_\s{i,des,0}$ the external and design-limited internal decay rates extrapolated to $M_\s{W}=0$, and $\tilde{m}_\s{e}$ and $\tilde{m}_\s{i}$ the exponential decay lengths for the external and design-limited internal components, respectively. From cavity simulations of the ideal design (i.e., containing no fabrication-induced losses) over 0--3 weak mirror cells (Appendix~\ref{sec:cav_design}), we extract $\tilde{m}_\s{e}=\num{0.925(3)}$ and $\tilde{m}_\s{i}=\num{1.005(8)}$. We also determine the internal loss fraction $\xi(M_\s{W})=\kappa_\s{i}^\s{sim}/(\kappa_\s{i}^\s{sim}+\kappa_\s{e}^\s{sim})$ from these simulations (superscript sim denotes simulated decay rates). Since $\tilde{m}_\s{e} \approx \tilde{m}_\s{i}$ (within \SI{10}{\percent}), and $\tilde{\kappa}_\s{e,0}\gg\tilde{\kappa}_\s{i,des,0}$ because $\xi<0.2$ over the full $M_\s{W}$ range, we can simplify our model to
\begin{equation}
    \tilde{\kappa}(M_\s{W}) =
    \tilde{\kappa}_\s{des,0} e^{-M_\s{W}/\tilde{m}_\s{e}}
    + \tilde{\kappa}_\s{i,fab},
    \label{eq:kappas}
\end{equation}
with $\tilde{\kappa}_\s{des,0}=\tilde{\kappa}_\s{e,0}+\tilde{\kappa}_\s{i,des,0}$. We use this model to fit the median decay rates to obtain the fabrication-limited internal decay rate, leaving $\tilde{\kappa}_\s{des,0}$ and $\tilde{\kappa}_\s{i,fab}$ as free parameters while fixing $\tilde{m}_\s{e}$ to its simulated value. The separate fits of chip~1 and chip~2 reveal a near-equal median fabrication-limited internal decay rate of $\tilde{\kappa}_\s{i,fab}/2\pi=$~\SI{35.9(17)}{\giga\hertz} and \SI{35.3(9)}{\giga\hertz}, respectively. This allows us to divide Fig.~\refsub{fig:2}{c} into the different coupling regimes. The dashed line at $\tilde{\kappa}_\s{i}=\tilde{\kappa}_\s{e}$ marks critical coupling. Here, the total decay rate is $2\tilde{\kappa}_\s{i}=2(\tilde{\kappa}_\s{i,des}+\tilde{\kappa}_\s{i,fab})$, with $\tilde{\kappa}_\s{i,des}=(\tilde{\kappa}-\tilde{\kappa}_\s{i,fab})\xi(M_\s{W})$. Beneath the critical coupling line lies the undercoupled regime ($\tilde{\kappa}_\s{i}>\tilde{\kappa}_\s{e}$), and above it the overcoupled regime ($\tilde{\kappa}_\s{i}<\tilde{\kappa}_\s{e}$).

The inset of Fig.~\refsub{fig:2}{c} shows three cavities with $M_\s{W}=2$, hosting SnV~1, 2, and 4, where we compare their total decay rates to the median. As these cavities are expected to be close to critical coupling, the total decay rate is equally sensitive to relative variations in the internal and external decay rates, $\sigma_{\kappa_\s{i}}/\kappa_\s{i}$ and $\sigma_{\kappa_\s{e}}/\kappa_\s{e}$, respectively. The external decay rate is less sensitive to fabrication-induced roughness and geometric perturbations than the internal decay rate, and the design-limited internal decay rate is small ($\xi<0.2$) and fixed by the nominal geometry. We therefore attribute most of the cavity-to-cavity variation in $\kappa$ at $M_\s{W}=2$ to variations in $\kappa_\s{i,fab}$. The lower total decay rates of the cavities hosting SnV~1 and SnV~4 then indicate a $\kappa_\s{i,fab}$ below the median $\tilde{\kappa}_\s{i,fab}$ and thus overcoupling. Similarly, we expect the cavity hosting SnV~2 to be undercoupled. The cavity hosting SnV~3 has $M_\s{W}=3$ and is therefore also expected to be undercoupled.

\begin{figure*}[t]
    \centering
    \includegraphics[width=\linewidth]{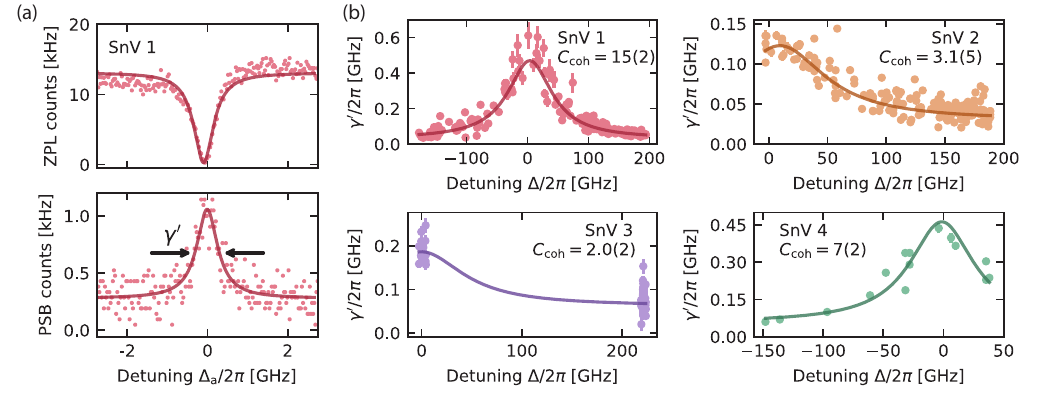}
    \caption{Coherent cavity-emitter coupling.
    \textbf{(a)} 
    We probe the cavity-emitter system with a resonant laser from the top and sweep the resonant laser over the SnV frequency. The collected light is split into the PSB and ZPL paths. In the ZPL path we observe the cavity transmission spectrum modulated by the emitter, giving rise to a transmission dip (Eq.~\ref{eq:transmission}). In the PSB we measure the Purcell-broadened emitter linewidth $\gamma'$.
    \textbf{(b)}
    Purcell-broadened emitter linewidth $\gamma'$ as a function of cavity-emitter detuning $\Delta=\omega_\s{c}-\omega_\s{a}$ for four SnVs. We retrieve the coherent cooperativity $C_\s{coh}$ from fitting the data to Eq. \ref{eq:linewidth}. The highest coherent cooperativity we measure is from SnV~1, yielding $C_\s{coh}=15(2)$.
    }
    \label{fig:3}
\end{figure*}

\section{Coherent Cavity-Emitter Coupling}

Following room-temperature cavity characterization, we cool chip~1 to \SI{5}{\kelvin} in a closed-cycle cryostat. We excite the devices from the top and collect the light leaving the devices via a tapered optical fiber in a lensed configuration (for setup details see Appendix~\ref{sec:cryo_setup}). To identify candidate cavity-coupled SnVs, we tune the cavity resonance across the SnV ZPL wavelength via gas tuning \cite{codreanu_aboveunity_2026} while recording photoluminescence spectra, and look for emitters whose brightness increases when the cavity is on resonance. Next, we investigate these SnVs further by tuning the cavity and emitter into resonance and probing the system via resonant photoluminescence excitation (PLE) experiments. 

We excite the cavity-emitter system with a resonant laser and split the collected light using a dichroic mirror into a ZPL path and a phonon sideband (PSB) path. In the absence of the emitter, when scanning the resonant laser frequency over the cavity frequency, we expect to observe the bare cavity Lorentzian transmission spectrum in the ZPL path. In the presence of a cavity-coupled emitter, the emitter strongly modulates the bare cavity Lorentzian spectrum. The transmission $T$ (in the weak excitation regime) then follows
\begin{equation}
\label{eq:transmission}
    T(\omega) = 
    \left|
    \frac{
    \sqrt{\kappa_\s{in}\kappa_\s{e}}
    }{
        \kappa/2 
        + i (\omega - \omega_\s c) 
        + \frac{g^2}{\gamma/2 + i(\omega - \omega_\s a)}
    }
    \right|^2,
\end{equation}
with $\kappa_\s{in}$ the incoupling rate, and $\omega$, $\omega_\s{c}$, and $\omega_\s{a}$ the resonant laser frequency, cavity frequency, and emitter frequency, respectively \cite{codreanu_aboveunity_2026}. The cavity quantum electrodynamics (cQED) parameters $g$, $\kappa$, and $\gamma$ are the cavity-emitter coupling rate, the cavity decay rate, and the cavity-detuned emitter linewidth, respectively. When the emitter and cavity are on resonance ($\omega_\s{c}=\omega_\s{a}$), we expect a symmetric dip in the transmission spectrum. The top panel of Fig.~\refsub{fig:3}{a} shows such a measurement for SnV~1, where we plot the ZPL count rate against the laser-emitter detuning $\Delta_\s{a} = \omega-\omega_\s{a}$. In the PSB (bottom panel of Fig.~\refsub{fig:3}{a}) we simultaneously observe the Purcell-broadened linewidth $\gamma'$ of the emitter.

We quantify the coherent SnV-cavity coupling strength through the coherent cooperativity $C_\s{coh}$ \cite{borregaardQuantumNetworksDeterministic2019}, defined via the cQED parameters as
\begin{equation}
    C_\s{coh} = \frac{4g^2}{\kappa \gamma}.
    \label{eq:ccoh}
\end{equation}
Measuring the Purcell-broadened linewidth $\gamma'$ of the emitter as a function of cavity-emitter detuning $\Delta=\omega_\s{c}-\omega_\s{a}$ allows us to retrieve the coherent cooperativity via
\begin{equation}
    \gamma'(\Delta) = \gamma \left(
        C_\s{coh}f(\Delta)+1
    \right),
    \label{eq:linewidth}
\end{equation}
where $f(\Delta)=1/(1+4\Delta^2/\kappa^2)$ accounts for the spectral mismatch \cite{codreanu_aboveunity_2026}.

Figure~\refsub{fig:3}{b} shows the Purcell-broadened linewidth $\gamma'$ of the emitter as a function of cavity-emitter detuning $\Delta$ for all investigated emitters. Scans in which the emitter ionized during the measurement are excluded (see Appendix~\ref{sec:filtering} for more details). For the measurements of SnV~1, 2, and 4 we interleave resonant laser scans and cavity spectra while the cavity red-shifts over the emitter (due to a small leak in the cryostat). From the resonant laser scans we extract the Purcell-broadened linewidth $\gamma'$ and emitter frequency $\omega_\s{a}$, whereas from the cavity spectra we retrieve the cavity frequency $\omega_\s{c}$ and decay rate $\kappa=\omega_\s{c}/Q$. For fitting Eq.~\ref{eq:linewidth} to the data of SnV~1 and SnV~2 we leave $\kappa$ as a free fit parameter. For SnV~3 and SnV~4, for which we obtained data at only a limited number of detunings, we fix the values for $\kappa$ to the values obtained from their respective cavity spectra.  

The fits in Fig.~\refsub{fig:3}{b} yield above-unity coherent cooperativities for all four investigated SnV centers, showing that the architecture fulfills the first requirement listed in Section~\ref{sec:main-device-design}. We note that SnV~1 reaches $C_\s{coh}=15(2)$ (a record value for SnV centers~\cite{codreanu_aboveunity_2026}) in a cavity expected to be overcoupled, meeting the second requirement. All extracted cQED parameters for the four emitters are listed in Table~\ref{tab:params} (Appendix~\ref{sec:cav_em_params}).

In total, we performed the initial gas-tuning measurement on 17 cavities, of which 12 showed at least one emitter with cavity-enhanced brightness. We investigated four of these emitters further, three of which displayed a transmission dip (SnV~1, 2, and 4). SnV~3 was identified directly via its transmission dip, without the initial gas-tuning measurement.

\section{Strain-tuning cavity-coupled emitters}

\begin{figure*}[t]
    \centering
    \includegraphics[width=\linewidth]{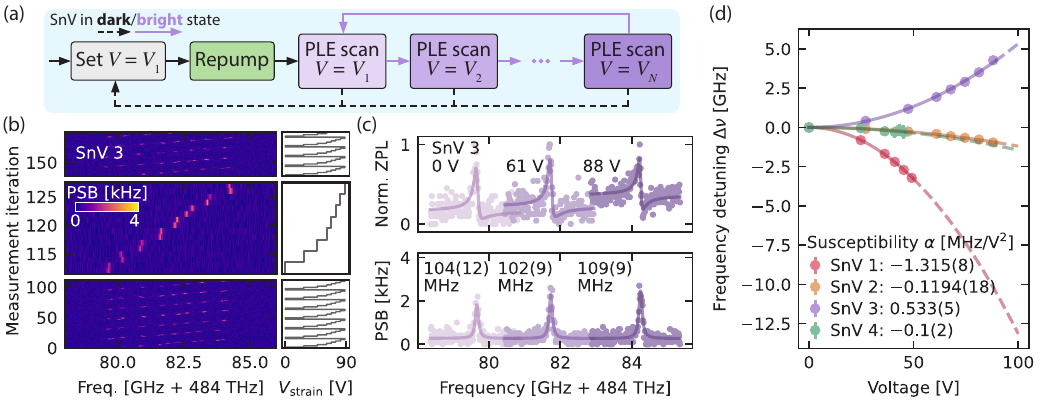}
    \caption{Strain-tuning cavity-coupled SnV centers.
    \textbf{(a)} 
    Measurement sequence for the conditional strained-PLE scans (see main text). 
    \textbf{(b)}
    A conditional strained-PLE sequence of SnV~3. For each measurement iteration the left panels show the PSB trace of the PLE scan whereas the right panels display the corresponding strain voltage. The middle panels show one complete voltage ladder in detail. For this measurement $V_\s{ladder}=[0,0,27,27,47,47,61,61,68,68,75,75,81,81,88,88]$ V.
    \textbf{(c)}
    ZPL and PSB traces of SnV~3 at three different voltages from the same ladder. Labels in the bottom panel denote $\gamma'/2\pi$, indicating a stable linewidth for the different voltages. 
    \textbf{(d)}
    Combined strain-tuning curves of all characterized emitters, obtained from averaging multiple conditional strained-PLE sequences. Strain susceptibility values $\alpha$ for all emitters are given in the legend. The dashed lines denote the strain-tuning extrapolation (from the fit) to a voltage of \SI{100}{V}, still safely below pull-in.
    }
    \label{fig:4}
\end{figure*}

Having identified four cavity-coupled emitters, we next characterize their strain tunability. To this end, we perform resonant PLE scans at different strain voltages to track the emitter frequency against strain voltage. Spectral jumps upon repumping of the emitter with off-resonant excitation (after ionization) and spectral diffusion in between subsequent PLE scans make it challenging to accurately isolate strain-induced frequency shifts. Note that while charge-resonance checks can efficiently mitigate such spectral jumps and diffusion~\cite{brevoordHeraldedInitializationCharge2024,waas_remote_2026}, such a procedure locks the emitter to the externally set laser frequency, while here we are interested in the tuning of the emitter itself. To cancel out effects due to repumping and to average out spectral diffusion, we run the modified sequence shown in Fig.~\refsub{fig:4}{a}, which we refer to as the conditional strained-PLE sequence.

In this measurement sequence, we start with a predefined voltage ladder $V_\s{ladder}=[V_1,V_2, \dots, V_N]$ containing our strain voltages of interest for the experiment, followed by setting the strain voltage to $V_1$ and applying a green repump pulse to probabilistically initialize the emitter to the bright state. Following a resonant PLE scan, we check if the emitter is in the dark or bright state by thresholding on a minimum number of counts in the PSB. If the emitter is dark (likely due to ionization), we restart the sequence by setting the strain voltage to $V_1$ and applying a repump pulse, whereas if the emitter is bright, we step to the next strain voltage in the voltage ladder and run a PLE scan. If the emitter is still bright after the PLE scan at the strain voltage $V_N$, we start the ladder again from $V_1$ without repumping.

For SnV~3 we show an exemplary conditional strained-PLE measurement result in Fig.~\refsub{fig:4}{b}. The left panel shows for each measurement iteration the PSB trace of the PLE scan, whereas the right panel shows the corresponding strain voltage from the voltage ladder. A zoom-in of a complete voltage ladder is shown in the middle panel. For this experiment we repeat each strain voltage from the ladder twice to probe the spectral diffusion in between scans. In Fig.~\refsub{fig:4}{c} we show three PLE scans (with simultaneous ZPL and PSB collection) from the same voltage ladder at different strain voltages. While tuning the SnV resonant frequency, we observe no significant broadening of the Purcell-broadened emitter linewidth $\gamma'$ in the PSB due to strain. More statistics on the emitter linewidth as a function of strain voltage are given in Appendix \ref{sec:linewidth}.

We present the full strain-tuning characterization of the four cavity-coupled emitters in Fig.~\refsub{fig:4}{d}. The strain-tuning curves are obtained by averaging the frequency shifts measured in each ladder from the conditional strained-PLE sequence. We fit the frequency detuning $\Delta\nu$ to $\Delta\nu(V)=\alpha V^2$, which assumes that the induced strain
scales quadratically with the applied strain voltage and that the SnV emission frequency
responds linearly to this strain. Although neither of these assumptions holds in general,
the model describes the data well over the applied voltage range. The
coefficient $\alpha$ serves as an effective measure of the strain susceptibility of our entire device-emitter system. Extracted values for $\alpha$ from the fits are listed in the legend of Fig.~\refsub{fig:4}{d}.

SnV~1 and SnV~4 belong to a device block consisting of six cavities whose springs share the same top electrode. One of these devices was broken, creating a lower-resistance path from the top electrode to the bottom electrode. This limited the voltage we could safely apply to SnV~1 and SnV~4, and is the reason why we only applied strain voltages up to \SI{50}{V}. Because the data from SnV 4 consist of a single voltage ladder, we manually add a compounding error of \SI{200}{MHz} per scan iteration. 

The results of Fig.~\refsub{fig:4}{d} demonstrate strain tuning of cavity-coupled emitters up to 4.3(2)~GHz (SnV~3). SnV~1, which has the highest coherent cooperativity, tunes by 3.2(3)~GHz at 50~V. Tests on a sacrificial device block consisting of six devices showed that voltages up to \SI{100}{V} can be applied safely without pull-in. The dashed lines in Fig.~\refsub{fig:4}{d} extrapolate the fits to this voltage and, assuming the quadratic dependence persists, project a tuning range exceeding \SI{12}{GHz} for SnV~1. 

To interpret these tuning ranges, we first consider the orientations of the SnV centers in the diamond crystal lattice. In a device oriented along the \hkl[110] crystallographic direction, there are two orientation classes an emitter can belong to: axial or transversal \cite{brevoordLargerangeTuningStabilization2025,clarkNanoelectromechanicalControlSpin2024b,meesalaStrainEngineeringSiliconvacancy2018}. As the strain field is confined to the center of the beam (see Fig.~\refsub{fig:1}{c}), an emitter that both strain tunes and couples coherently to the cavity must sit close to the center of the central lobes of the optical mode. At these positions, transversal emitters have a much larger overlap between their optical transition dipole and the TE-like cavity mode than axial emitters, making them far more likely to reach $C_\s{coh}>1$. We therefore expect that all four characterized SnV centers belong to the transversal orientation class (see Appendix~\ref{sec:comp_hole_fb}) (the setup used here did not allow independent confirmation of this via magneto-optical spectroscopy~\cite{rosenthalMicrowaveSpinControl2023,guoMicrowaveBasedQuantumControl2023}).

Besides sharing the same orientation class, all four SnVs are implanted \SI{70}{nm} below the diamond surface (\SI{14}{nm} straggle), in devices with an average thickness of \SI{230}{nm}. Therefore, all the SnVs are located above the neutral plane of the device, and we expect them to tune in the same direction. We attribute the opposite tuning we observe in Fig.~\refsub{fig:4}{d} to ice formation on the devices originating from gas tuning and a small cryostat leak. A non-conformal ice layer can modify the strain and actuation of the beam, changing both the magnitude and the sign of the tuning. Consistent with this, an earlier measurement of SnV 3 showed over \SI{12}{\giga\hertz} of tuning at \SI{80}{\volt} (in the same direction), compared to 4.3(2) GHz at the same voltage in Fig.~\refsub{fig:4}{d}. That measurement did not use the conditional strained-PLE sequence and is therefore not included.

Apart from their sign, the tuning ranges in Fig.~\refsub{fig:4}{d} are comparable to those reported for SnVs in waveguides. Reference~\cite{brevoordLargerangeTuningStabilization2025} reports close to \SI{6}{\giga\hertz} of tuning for a transversal SnV at a bias voltage of \SI{75}{\volt}, and Ref.~\cite{raniwala_full-stack_2026} reports \SI{5}{\giga\hertz} at \SI{100}{\volt} for an unspecified SnV orientation. In comparison, we reach \SI{4.3(2)}{\giga\hertz} at \SI{88}{\volt} for SnV~3, and \SI{3.2(3)}{\giga\hertz} at only \SI{50}{\volt} for SnV~1, which is projected to exceed \SI{12}{\giga\hertz} at \SI{100}{\volt}. Our devices thus achieve tuning ranges of cavity-coupled emitters similar to those of transversal emitters in waveguides.

\section{Outlook}
We have demonstrated strain tuning of diamond tin-vacancy centers coherently coupled to nanophotonic cavities. The MEMS cavity architecture presented here is not specific to the tin-vacancy center: by scaling the cavity design to the relevant wavelength, it can be directly applied to other group-IV color centers such as the silicon-, germanium-, and lead-vacancy centers. By combining the excellent optical properties of cavity-coupled diamond group-IV emitters with tunability of their optical transition frequency in an on-chip device, our architecture thus addresses an important scaling challenge for cavity-enhanced diamond spin-photon interfaces, opening the door to a new set of quantum networking experiments.

The obtained coherent cooperativities, reaching up to \num{15(2)}, are sufficient for high outcoupling efficiencies and high-fidelity spin-dependent cavity reflections. The emitter-cavity coherent outcoupling scales as $C_\s{coh}/(1+C_\s{coh})$, which exceeds \SI{93}{\percent} for $C_\s{coh} = 15$. Similarly, the contrast of spin-dependent cavity reflections saturates for $C_\s{coh} \gg 1$, enabling high-fidelity entangling operations. 

The overcoupling, which sets the fraction of cavity photons coupled into the waveguide, can still be significantly increased, improving the efficiency of both photon collection and reflection-based spin-photon operations. The overcoupling is currently constrained by the median fabrication-induced internal losses of $\tilde{\kappa}_\s{i,fab}/2\pi=$ \SI{35.9(17)}{\giga\hertz} from devices fabricated via the quasi-isotropic etch method~\cite{khanalilooHighQMonolithicDiamond2015,mouradianRectangularPhotonicCrystal2017,mitchellRealizing3000002019a,kurumaCouplingSingleTinvacancy2021b,rugarQuantumPhotonicInterface2021,codreanu_aboveunity_2026}. Thin-film diamond
\cite{guoTunableTransferableDiamond2021,guoDirectbondedDiamondMembranes2024,riedel_scalable_2026,oh_spin-embedded_2026}
has emerged as a promising platform for photonic crystal cavities with lower internal losses, reaching internal decay rates down to $\kappa_\s{i}/2\pi=$~\SI{2.3(5)}{\giga\hertz} \cite{dingHighQCavityInterface2024b}.
Lowering $\tilde{\kappa}_\s{i,fab}$ to this level allows the cavities to operate deeper in the overcoupled regime while maintaining, or even increasing, the current coherent cooperativity.

Further extending the strain-tuning range would allow for more emitters from the inhomogeneous distribution to be tuned to a common frequency. In the current TE-like cavity design, only transversal emitters couple strongly to the cavity mode, but their orientation relative to the device does not allow for the maximum tuning range. In contrast, with a transverse-magnetic (TM)-like cavity, the transition dipole of the axial emitters has significant overlap with the cavity mode while providing access to their strong strain tunability. Switching to a TM-like cavity design thus offers a larger tuning range, at the cost of a slightly reduced maximum dipole overlap compared to a transversal emitter in a TE-like cavity (by roughly a factor of $\sqrt{2}$). Alternatively, rotating the orientation of the TE-like cavity design with respect to the \hkl[110] crystallographic axis --- possible for fabrication processes on thin-film diamond \cite{dingHighQCavityInterface2024b,ding_purcell-enhanced_2025,lee_quantum_2026,oh_spin-embedded_2026,riedel_scalable_2026} and fully compatible with the presented device architecture --- enables a continuous trade-off between achievable coherent cooperativity and strain-tuning range. As the currently obtained coherent cooperativity exceeds the minimum requirement for efficient outcoupling and high-fidelity spin-dependent reflections, both approaches offer a viable route to trade coherent cooperativity for a larger strain-tuning range.

\medskip
\textit{Note added.} After completion of our manuscript, we became aware of related work demonstrating passive strain control of cavity-coupled diamond group-IV color centers~\cite{dietzInPreparation}.

\begin{acknowledgments}
We thank Gerben M. Timmer and Killian T. Schwager for fruitful discussions on cavity design; Caroline E. Smulders and Nina Codreanu for valuable discussions related to diamond nanofabrication; and Raymond Vermeulen for building the current sense box. We acknowledge the Kavli Nanolab Delft for the use of its cleanroom facilities and thank its staff for technical assistance.

We acknowledge financial support from the joint research program “Modular quantum computers” by Fujitsu Limited and Delft University of Technology co-funded by the Netherlands Enterprise Agency under project number PPS2007, from the Dutch Research Council (NWO) through the Spinoza prize 2019 (project number SPI 63-264) and from the Dutch Ministry of Economic Affairs and Climate Policy (EZK) as part of the Quantum Delta NL programme.

The authors acknowledge the use of Claude Opus 5.5 (Anthropic) during the preparation of this manuscript to assist with text refinement, editing the code that plots the figures, finding relevant literature, and organizing the openly available data repository. Its use in developing the PLE filtering algorithm is described in Appendix~\ref{sec:filtering}. All AI-assisted work was directed, reviewed, and validated by the authors.

\end{acknowledgments}
\section*{Author contributions}
L.G.C.W. and L.O. designed the devices, with contributions from T.I. and K.K. during the initial design phase and from D.B.R. throughout. L.G.C.W. and L.O. fabricated the devices and performed the room-temperature characterization. Y.H. rebuilt and upgraded the room-temperature characterization setup. T.D., J.F., N.B., T.T., and D.B.R. upgraded the cryogenic setup. L.G.C.W. performed the cryogenic experiments and analyzed both the room-temperature and cryogenic data. L.G.C.W. and R.H. wrote the manuscript with input from all authors. R.H. supervised the experiments.

\section*{Competing interests}
L.G.C.W., L.O., D.B.R., T.I., K.K., and R.H. are inventors on a patent application filed by Delft University of Technology related to this work.

\section*{Data availability}
The datasets that support this manuscript are openly available at 4TU.ResearchData~\cite{4TU}.

\appendix

\section{Cavity design}
\label{sec:cav_design}
\begin{figure*}[tp]
    \centering
    \includegraphics[width=\linewidth]{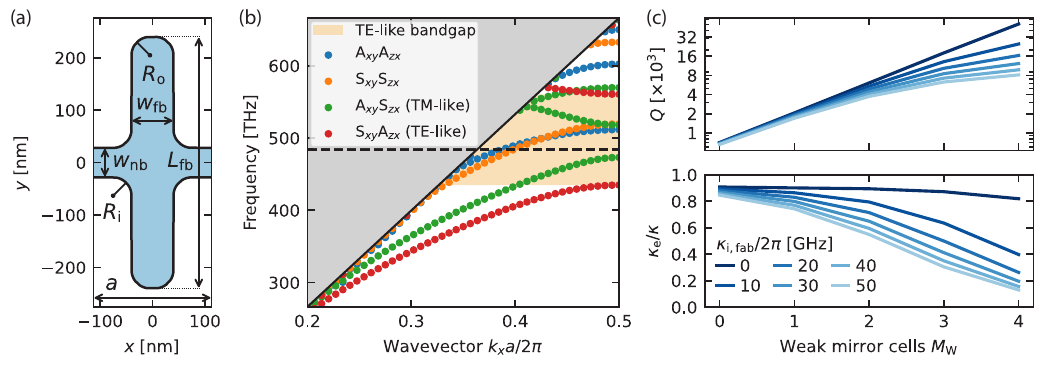}
    \caption{
    Fishbone cavity simulations.
    \textbf{(a)}
    Definition of the fishbone unit cell parameters.
    \textbf{(b)}
    Simulated bandstructure of the fishbone unit cell for the parameters listed in Table~\ref{tab:cav_params}. Modes are labeled S (symmetric) or A (antisymmetric) according to the symmetry of the electric-field components parallel to the $xy$ and $zx$ mirror planes. The dashed line denotes the SnV ZPL frequency.
    \textbf{(c)}
    Simulated quality factor $Q$ and coupling ratio $\kappa_\s{e}/\kappa$ for different numbers of weak mirror cells $M_\s{W}$ and for several values of the fabrication-induced internal decay rate $\kappa_\s{i,fab}$ (color scale). The fabrication-induced internal decay rate $\kappa_\s{i,fab}$ is not simulated but added to the simulated design-limited internal decay rate $\kappa_\s{i,des}$, such that $\kappa = \kappa_\s{e} + \kappa_\s{i,des} + \kappa_\s{i,fab}$.
    }
    \label{fig:sup_cav_sims}
\end{figure*}

The fishbone unit cell and its defining parameters are presented in Fig.~\refsub{fig:sup_cav_sims}{a}. We optimize these parameters in two stages: a gradient-descent optimization of the isolated unit cell, followed by a fine-tuning of the parameters via full cavity simulations. We simulate both the unit-cell bandstructure and the full cavity with the finite-difference time-domain (FDTD) solver Tidy3D~\cite{tidy3d}.

\begin{table}[tbp]
    \caption{Cavity design parameters.}
    \label{tab:cav_params}
    \centering
    \begin{tabular}{|c|c|c|}
        \hline
        Parameter & Symbol & Value\\
        \hline
        \hline
        Lattice constant & $a$ & \SI{225}{\nano\metre}\\
        \hline
        Nanobeam width & $w_\s{nb}$ & \SI{60}{\nano\metre} \\
        \hline
        Fishbone width & $w_\s{fb}$ & \SI{80}{\nano\metre} \\
        \hline
        Fishbone length & $L_\s{fb}$ & \SI{480}{\nano\metre} \\
        \hline
        Device thickness & $t_\s{dev}$ & \SI{210}{\nano\metre} \\
        \hline
        Inner radius & $R_\s{i}$ & \SI{35}{\nano\metre} \\
        \hline
        Outer radius & $R_\s{o}$ & \SI{35}{\nano\metre} \\
        \hline
        Strong mirror cells & $M_\s{S}$ & 40 \\
        \hline
        Weak mirror cells & $M_\s{W}$ & 0--3 \\
        \hline
        Defect region cells & $2N+1$ & 15 \\
        \hline
        Taper curvature exponent & $\eta$ & 1.05 \\
        \hline
        Max. fractional reduction & $d$ & 0.261 \\
        \hline
        Device scaling & $S_\s{dev}$ & \SI{90.5}{\percent}--\SI{101.5}{\percent} \\
        \hline
    \end{tabular}
\end{table}

For the gradient-descent optimization of the unit cell, we run six simulations per iteration: one with the base design, and five in which a single parameter ($w_\s{fb}$, $L_\s{fb}$, $R_\s{i}$, $R_\s{o}$, or $t_\s{dev}$) is slightly perturbed. For each simulation we evaluate the cost function, approximate the local gradient, and update the parameters for the next iteration. Our cost function aims to maximize the TE-like midgap ratio (the bandgap width divided by its center frequency) and to lower the frequency of the dielectric band edge. We add penalty terms to the cost function to keep the design compatible with the quasi-isotropic etch fabrication process. These penalties increase linearly once $L_\s{fb}>\SI{450}{nm}$, $R_\s{i}<\SI{22.5}{nm}$, $R_\s{o}<\SI{22.5}{nm}$, or $t_\s{dev}>\SI{225}{nm}$. This last constraint is particularly important. Although a thicker device would increase the midgap ratio further, high-fidelity pattern transfer of the design into the diamond requires a thin hardmask, which can only withstand a limited etch depth and therefore restricts the final device thickness.

Next, we use the optimized unit cell to construct a full cavity. The defect region of the cavity consists of $2N+1$ unit cells, indexed by $j=-N,\dots,N$, with $j=0$ at the cavity center. We adiabatically vary the lattice constant from the mirror regions toward the center of the defect region to confine the cavity mode. The local lattice constant $a_i$, with $i=0,\dots,N-1$, is defined as the center-to-center distance between unit cells $i$ and $i+1$ for the right side of the cavity. By symmetry, the same spacing separates the unit cells $-i$ and $-(i+1)$ for the left side of the cavity. We use a cubic-like function for the tapering of the local lattice constant, given by
\begin{equation}
    a_i = a \left(
        1-d\left(
            2y_i^3-3y_i^2+1
        \right)
    \right),
\end{equation}
with $y_i$ defined as
\begin{equation}
    y_i =
    \begin{cases}
    \frac{1}{2}\left(2x_i\right)^{\eta}, & x_i \leq 0.5, \\[4pt]
    1 - \frac{1}{2}\left(2(1 - x_i)\right)^{\eta}, & x_i > 0.5,
    \end{cases}
\end{equation}
where $x_i=i/(N-1)$ is the normalized gap index, $a$ the lattice constant of the mirror regions, $d$ the maximum fractional reduction of the lattice constant, and $\eta$ the taper curvature exponent. This gives $a_0=a(1-d)$ for the two central unit cell spacings and $a_{N-1} = a$ at the transition to the mirror region.

In the second stage, we fine-tune the design by sweeping each cavity parameter independently over a small range around its optimized unit-cell value, minimizing the mode volume and maximizing $\kappa_\s{e}/\kappa$. The final cavity design parameters are listed in Table~\ref{tab:cav_params}. For these parameters, we show the simulated bandstructure of the unit cell in Fig.~\refsub{fig:sup_cav_sims}{b} and the simulated quality factors and $\kappa_\s{e}/\kappa$ in Fig.~\refsub{fig:sup_cav_sims}{c}. 

\section{Device design}
\label{sec:dev_design}
\begin{figure*}[tp]
    \centering
    \includegraphics[width=\linewidth]{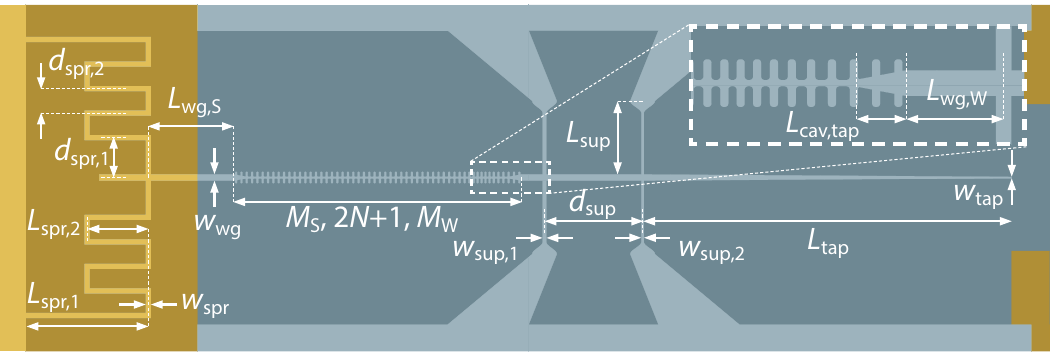}
    \caption{
    Device design. Numerical values of the parameters are listed in Tables~\ref{tab:cav_params} and~\ref{tab:dev_params}.
    }
    \label{fig:sup_dev}
\end{figure*}

The full MEMS cavity device is shown in Fig.~\ref{fig:sup_dev}, together with its defining parameters. Starting from the left, the spring connects the device to the bulk substrate, and thin-film electrodes on top of the spring and on the substrate below enable electrostatic actuation. The spring is further connected through a waveguide to the strong mirror of the cavity. The weak mirror of the cavity terminates in a coupling waveguide, held up by two sets of support bars. Finally, a waveguide taper enables contact coupling to a tapered optical fiber.

Numerical values for the cavity parameters are listed in Table~\ref{tab:cav_params}, and the remaining device parameters in Table~\ref{tab:dev_params}.

\begin{table}[tbp]
    \caption{Device design parameters.}
    \label{tab:dev_params}
    \centering
    \begin{tabular}{|c|c|c|}
        \hline
        Parameter & Symbol & Value\\
        \hline
        \hline
        Support bar length & $L_\s{sup}$ & \SI{3}{\micro\metre}\\
        \hline
        Cavity taper length & $L_\s{cav,tap}$ & \SI{500}{\nano\metre} \\
        \hline
        Taper length & $L_\s{tap}$ & \SI{15}{\micro\metre} \\
        \hline
        Waveguide length (weak-mirror side) & $L_\s{wg,W}$ & \SI{875}{\nano\metre} \\
        \hline
        Waveguide length (strong-mirror side) & $L_\s{wg,S}$ & \SI{3.5}{\micro\metre} \\
        \hline
        Spring length 1 & $L_\s{spr,1}$ & \SI{5}{\micro\metre} \\
        \hline
        Spring length 2 & $L_\s{spr,2}$ & \SI{2.5}{\micro\metre} \\
        \hline
        Waveguide width & $w_\s{wg}$ & \SI{250}{\nano\metre}\\
        \hline
        Taper width & $w_\s{tap}$ & \SI{50}{\nano\metre} \\
        \hline
        Spring width & $w_\s{spr}$ & \SI{200}{\nano\metre} \\
        \hline
        Support bar width 1 & $w_\s{sup,1}$ & \SI{150}{\nano\metre} \\
        \hline
        Support bar width 2 & $w_\s{sup,2}$ & \SI{100}{\nano\metre} \\
        \hline
        Support bar spacing & $d_\s{sup}$ & \SI{4}{\micro\metre} \\
        \hline
        Spring spacing 1 & $d_\s{spr,1}$ & \SI{1.6}{\micro\metre} \\
        \hline
        Spring spacing 2 & $d_\s{spr,2}$ & \SI{1}{\micro\metre} \\
        \hline
    \end{tabular}
\end{table}

\section{Hole-based vs. fishbone cavities}
\label{sec:comp_hole_fb}
\begin{figure*}[tp]
    \centering
    \includegraphics[width=\linewidth]{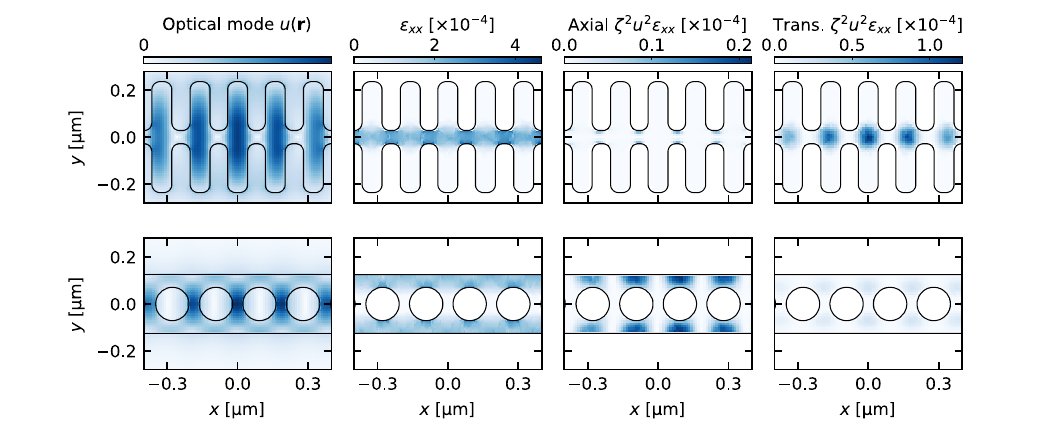}
    \caption{
    Hole-based vs. fishbone design. For both the hole-based and the fishbone design, we show the optical mode $u(\mathbf{r})$ (defined in the text), the axial strain field $\varepsilon_{xx}$, and a figure of merit containing the dipole overlap $\zeta$, optical mode $u(\mathbf{r})$, and the axial strain $\varepsilon_{xx}$, for an axial and a transversal SnV.
    }
    \label{fig:comp_hole_fb}
\end{figure*}
To compare the hole-based and fishbone cavity designs, we simulate both the optical mode (with Tidy3D \cite{tidy3d}) and the electromechanically induced strain field at the expected emitter depth (with COMSOL Multiphysics \cite{comsol}). The optical simulations return the electric field distribution $\mathbf{E}(\mathbf{r})$, from which we calculate the normalized optical mode profile $u(\mathbf{r})=\sqrt{\epsilon(\mathbf{r})|\mathbf{E}(\mathbf{r})|^2/\max\{\epsilon(\mathbf{r})|\mathbf{E}(\mathbf{r})|^2\}}$, where $\epsilon(\mathbf{r})$ is the permittivity distribution \cite{reisererCavitybasedQuantumNetworks2015,codreanu_aboveunity_2026}. Figure~\ref{fig:comp_hole_fb} shows $u(\mathbf{r})$ for both cavity designs (leftmost panels) alongside the simulated axial strain field $\varepsilon_{xx}(\mathbf{r})$ under application of \SI{140}{\volt} (second column). Qualitatively, the region of maximum strain overlaps with the optical mode maximum for the fishbone design, whereas for the hole-based design it does not. To quantify this difference, we consider the figure of merit
\begin{equation}
    \mathcal{F}= \zeta^2(\mathbf{r})u^2(\mathbf{r})\varepsilon_{xx}(\mathbf{r}),
\end{equation}
with $\zeta=|\hat{d}\cdot\hat{\mathbf{E}}(\mathbf{r})|$ the overlap between the SnV dipole $\hat{d}$ and the electric field unit vector $\hat{\mathbf{E}}(\mathbf{r})$. We choose this figure of merit because the coherent cooperativity scales as $C_\s{coh}\propto\zeta^2(\mathbf{r})u^2(\mathbf{r})$ \cite{janitzCavityQuantumElectrodynamics2020,codreanu_aboveunity_2026}, and together with $\varepsilon_{xx}$, it indicates locations of simultaneous coherent coupling and strain tuning.

In the two right-hand columns of Fig.~\ref{fig:comp_hole_fb}, we plot the figure of merit $\mathcal{F}$ for an axial and a transversal SnV in both cavity designs. The highest $\mathcal{F}$ is achieved for a transversally oriented SnV in a fishbone cavity. Conversely, an axial emitter in a fishbone cavity is unlikely to be both well coupled and strain tunable. For the hole-based design, the highest $\mathcal{F}$ is achieved for an axial emitter. However, the emitter would have to be at the edge of the beam, where nearby surface charges could cause additional spectral diffusion. Moreover, $\mathcal{F}$ is more than a factor of 5 lower than for the fishbone design. The fishbone design thus presents an advantage over the hole-based design for strain-tuning cavity-coupled emitters.  

\section{Coherent photon outcoupling efficiency}
\label{sec:coh-outcoupling}
We model the color center as a two-level emitter described by its cavity-detuned linewidth $\gamma$ (including dephasing) and its lifetime-limited cavity-detuned linewidth $\gamma_0$. In the Purcell regime ($\gamma,\gamma_\s{cav}\ll\kappa$)~\cite{reisererCavitybasedQuantumNetworks2015}, a cavity with decay rate $\kappa$ on resonance with the emitter acts as an additional decay channel, broadening the emitter linewidth by $\gamma_\s{cav}=C\gamma_0=C_\s{coh}\gamma$, with $C$ the cooperativity and $C_\s{coh}$ the coherent cooperativity. Upon decay of the emitter, the probability that it emits into the cavity mode is
\begin{equation}
    \beta_\s{cav} = \frac{\gamma_\s{cav}}{\gamma_0 + \gamma_\s{cav}} = \frac{C}{1+C}.
\end{equation}
Writing $\kappa=\kappa_\s{e}+\kappa_\s{i}$, with $\kappa_\s{e}$ the external decay rate into the collection path and $\kappa_\s{i}$ the internal decay rate describing all other loss channels, a fraction $\kappa_\s{e}/\kappa$ of the cavity photons leaks into the collection path, resulting in a total outcoupling efficiency
\begin{equation}
    \beta_\s{e} = \frac{\kappa_\s{e}}{\kappa_\s{e}+\kappa_\s{i}} \frac{C}{1+C}.
\end{equation}
Assuming the cavity leaves the pure dephasing rate $\gamma-\gamma_0$ unchanged, the indistinguishability of the emitted photons is given by the ratio of the lifetime-limited to the total linewidth (both broadened by the cavity)~\cite{grangeCavityFunneledGenerationIndistinguishable2015}, as
\begin{equation}
    \eta_\s{ind} = \frac{\gamma_0+\gamma_\s{cav}}{\gamma+\gamma_\s{cav}}=\frac{1+C}{C}\frac{C_\s{coh}}{1+C_\s{coh}}.
\end{equation}
The total coherent photon outcoupling efficiency is then
\begin{equation}
    \beta_\s{e,coh}=\eta_\s{ind}\beta_\s{e} = \frac{\kappa_\s{e}}{\kappa_\s{e}+\kappa_\s{i}} \frac{C_\s{coh}}{1+C_\s{coh}}.
\end{equation}

\section{Device fabrication}
\label{sec:dev_fab}
As mentioned in the main text, the device fabrication consists of three main stages: SnV center creation, fabrication of the suspended diamond nanostructures, and electrode fabrication. The second stage ends with an additional focused ion-beam (FIB) milling step to fully release the MEMS springs.

The SnV center creation process starts from \hkl(001) surface-oriented electronic-grade diamond plates with \hkl<110>-oriented edges (Element Six). The diamonds are first cleaned by a soak in \ce{HF} (\SI{40}{\percent}), followed by a clean in piranha solution (3:1 ratio of \ce{H2SO4} (\SI{95}{\percent}) : \ce{H2O2} (\SI{31}{\percent}) heated to \SI{80}{\degreeCelsius}). Next, we remove the top \SI{\sim10}{\micro\meter} of the diamonds via inductively coupled plasma reactive-ion etching (ICP-RIE) with \ce{Ar}/\ce{Cl2}- and \ce{O2}-based chemistries, eliminating the subsurface damage introduced by polishing. We then implant \ce{^{120}Sn} ions at an energy of \SI{270}{\kilo\electronvolt} and an implantation angle of \SI{7}{\degree}. Each half of each diamond receives a different implantation dose, \SI{3e10}{ions\per\centi\meter\squared} and \SI{1e11}{ions\per\centi\meter\squared}. All experiments in the main text were performed on the high-dose half of each diamond.

Prior to annealing, we clean the diamonds in piranha solution, followed by tri-acid cleaning (1:1:1 ratio of \ce{H2SO4} (\SI{95}{\percent}) : \ce{HClO4} (\SI{70}{\percent}) : \ce{HNO3} (\SI{65}{\percent}) at \SI{200}{\degreeCelsius}) in a microwave digestion system (Milestone, ETHOS LEAN). Using the surface-protected annealing method \cite{codreanuDiamondNanophotonicDevices2025}, we anneal the diamonds at low pressure and high temperature, where we hold the maximum temperature of \SI{1100}{\degreeCelsius} for \SI{4}{\hour}. To finalize the SnV creation process, we perform a final tri-acid cleaning step.

The diamond nanostructures are fabricated via the quasi-isotropic etch fabrication method \cite{khanalilooHighQMonolithicDiamond2015,mouradianRectangularPhotonicCrystal2017,mitchellRealizing3000002019a,kurumaCouplingSingleTinvacancy2021b,rugarQuantumPhotonicInterface2021,codreanu_aboveunity_2026}, the specific implementation of which was mainly developed in Ref.~\cite{codreanuDiamondNanophotonicDevices2025}. Following a clean in piranha solution, we deposit an \SI{\sim 86}{\nano\metre} \ce{SiN_x} hardmask on the diamonds via inductively coupled plasma-enhanced chemical vapor deposition. Next, we vapor-prime the diamonds with hexamethyldisilazane (HMDS) to promote adhesion, and then spin-coat \SI{\sim220}{\nano\metre} positive-tone electron-beam resist AR-P~6200.09 and \SI{\sim40}{\nano\metre} conductive polymer AR-PC~5090. After electron-beam exposure, we remove the conductive polymer by soaking in deionized (DI) water and develop the resist by subsequent immersion in pentyl acetate, ortho-xylene, and isopropyl alcohol (IPA). The developed pattern in the resist is transferred into the \ce{SiN_x} layer via ICP-RIE with a \ce{CHF3}/\ce{O2} chemistry. Following resist removal in remover PRS 3000 at \SI{80}{\degreeCelsius} and a piranha solution clean, we transfer the pattern of the \ce{SiN_x} hardmask into the diamond through an anisotropic \ce{O2}-based ICP-RIE etch. We aim for an anisotropic etch depth of $\sim2\times$ the targeted device thickness to leave sufficient room for a complete undercut in the next steps. 

To protect the exposed sidewalls of the diamond nanostructures, we deposit \SI{\sim25}{\nano\metre} of \ce{AlO_x} using atomic-layer deposition. An anisotropic ICP-RIE etch based on a \ce{BCl3}/\ce{Cl2} chemistry removes the \ce{AlO_x} on top of the devices and on the bottom plane, exposing the diamond on the bottom plane next to the devices while leaving the layer on the sidewalls intact. Next, we perform the quasi-isotropic etch process at a platen temperature of \SI{250}{\degreeCelsius}, as in Refs.~\cite{codreanu_aboveunity_2026,waas_remote_2026,brevoordLargerangeTuningStabilization2025}. The quasi-isotropic etch process is run in multiple rounds, with each round consisting of quasi-isotropic etching, SEM inspection to monitor the progress of the etch, and an acetone/IPA rinse to clean off any carbon tape residues. In total, we ran 10~rounds for chip~1 and 7~rounds for chip~2, reaching a device thickness of \SI{\sim 232}{\nano\metre} and \SI{\sim 239}{\nano\metre}, respectively.

\begin{figure}[tbp]
    \centering
    \includegraphics[width=\linewidth]{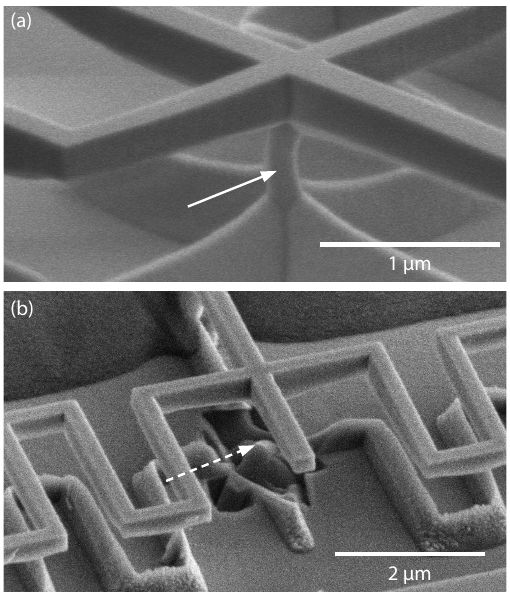}
    \caption{
    FIB milling.
    \textbf{(a)}
    SEM image of a diamond pillar under the spring that remained after quasi-isotropic etching, indicated by the arrow.
    \textbf{(b)}
    The diamond spring structure after two rounds of ion milling from opposite sides, before removal of the protective mask. The dashed arrow indicates the position where the pillar was before milling.
    }
    \label{fig:FIB}
\end{figure}

Although the fishbone cavities were fully suspended, the MEMS springs remained attached to the bulk substrate by a pillar (Fig.~\refsub{fig:FIB}{a}), hindering the actuation of the MEMS. In this work, we remove these pillars via \ce{Ga} focused ion-beam (FIB) milling. Because \ce{Ga} ions can implant in the diamond and introduce damage and background fluorescence, we protect the cavities and coupling waveguides (weak-mirror side) from accidental FIB exposure. We realize a protective mask by spin-coating a \SI{\sim2.2}{\micro\metre}-thick layer of positive-tone photoresist (AZ 1518). Using a laser writer, we open small windows at the spring locations, leaving the cavities and coupling waveguides covered. After exposure, we develop the resist in AZ 726 MIF, followed by a rinse in DI water. To protect the photoresist from SEM imaging, we sputter-deposit a \SI{\sim35}{\nano\metre}-thick \ce{Cr} film. During FIB processing, we navigate using SEM imaging and switch to FIB imaging only for the final alignment on each pillar, minimizing \ce{Ga} exposure. We mill each pillar from two opposite sides at a polar angle of \SI{52}{\degree}, using an acceleration voltage of \SI{30}{\kilo\volt} and a beam current of \SI{40}{\pico\ampere}. Figure~\refsub{fig:FIB}{b} shows a spring after pillar removal. Finally, we strip the \ce{Cr} in TechniEtch Cr01 and the photoresist in PRS 3000 at \SI{80}{\degreeCelsius}, followed by a final clean in piranha solution.

The \ce{Au} strain-tuning electrodes and \ce{Al} bond pads are fabricated via two rounds of lift-off. We use four layers of methyl methacrylate (MMA) 8.5 EL11 (\SI{\sim2}{\micro\metre}), two layers of poly-MMA (PMMA) 950K A4 (\SI{\sim400}{\nano\metre}), and one layer of conductive polymer AR-PC~5090 (\SI{\sim40}{\nano\metre}) as the lift-off stack. After electron-beam exposure, we first remove the conductive polymer by soaking in DI water and then develop the resist stack by submersion in pentyl acetate, ortho-xylene, and IPA. Lift-off is performed in PRS 3000 at \SI{80}{\degreeCelsius}. We use electron-beam evaporation to deposit a \SI{3}{\nano\metre} \ce{Ti} adhesion layer and a \SI{40}{\nano\metre} \ce{Au} film for the strain-tuning electrodes in the first lift-off round. In the second round, we evaporate \SI{250}{\nano\metre} of \ce{Al} for the bond pads.

\section{Room-temperature setup}
\label{sec:rt_setup}
\begin{figure}[tbp]
    \centering
    \includegraphics[width=\linewidth]{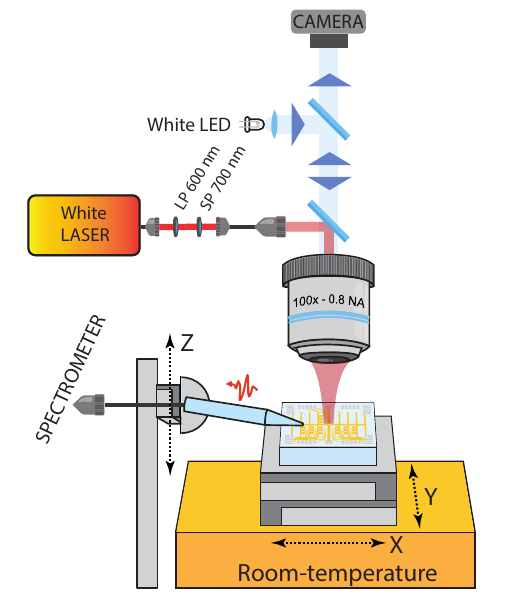}
    \caption{
    The room-temperature characterization setup.
    }
    \label{fig:rt_setup}
\end{figure}
Figure~\ref{fig:rt_setup} shows a schematic of the room-temperature cavity characterization setup. Light from a supercontinuum white-light laser (NKT Photonics, SC450-2) is spectrally filtered to \qtyrange{600}{700}{\nano\meter} using a long-pass (LP) filter and a short-pass (SP) filter. The filtered light is then focused onto the cavity devices from above with an objective (Nikon, TU Plan ELWD, $100\times$, NA 0.8). Light scattered into the cavity mode is collected through a tapered optical fiber and is routed to a spectrometer (Teledyne Princeton Instruments, SpectraPro HRS-500) with a \num{2400}~lines/mm grating. The diamond chip is mounted on an XY piezo stack (SmarAct, CLS-5252), which positions the devices relative to the fiber and objective. The tapered fiber is held on a manually set angle mount on top of a Z piezo positioner (SmarAct, SLC-1730), which sets the fiber height above the device. The devices and fiber are illuminated with a white LED and imaged onto a CMOS camera (Thorlabs, CS165CU/M).

\section{Cryogenic setup}
\label{sec:cryo_setup}
\begin{figure*}[tp]
    \centering
    \includegraphics[width=\linewidth]{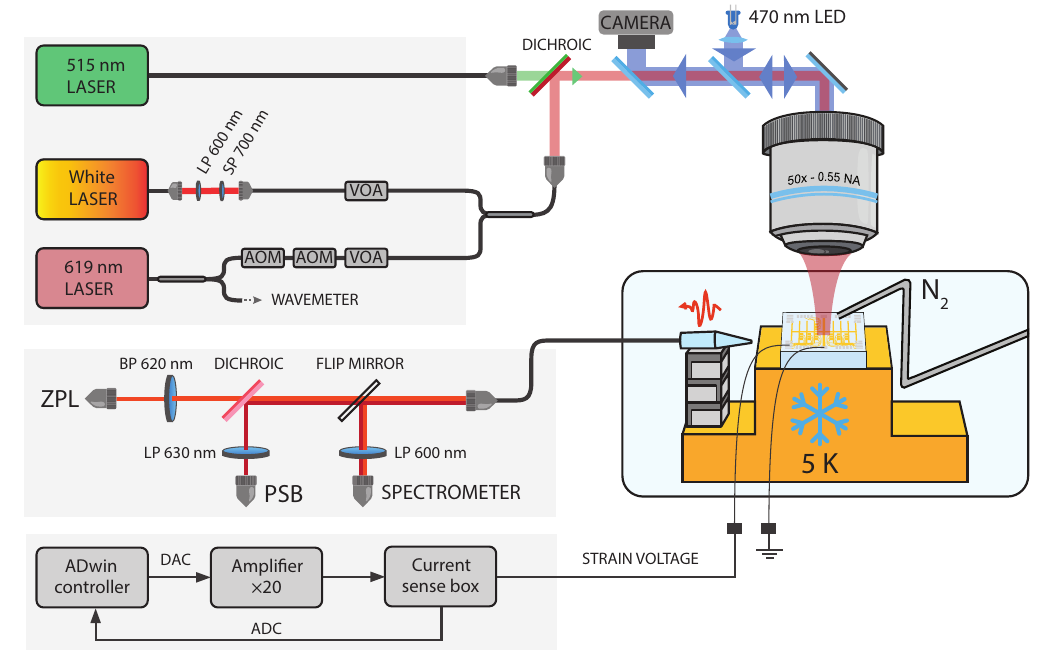}
    \caption{
    The cryogenic measurement setup.
    }
    \label{fig:cryo_setup}
\end{figure*}
The cryogenic setup is shown schematically in Fig.~\ref{fig:cryo_setup}. A closed-cycle cryostat (Montana Instruments, Cryostation s50) cools the diamond chip to \SI{\sim5}{\kelvin}. The cryostat hosts an \ce{N2} gas line (Quantum Design, MI-4100-1184) for gas tuning, with an external leak valve (Nenion, UHV-Leakvalve ND 3) to control the \ce{N2} flow rate. A tapered optical fiber (Thorlabs, SM600) is positioned inside the cryostat with an XYZ piezo stack (attocube, ANPx51/ANPx51/ANPz51) and exits the chamber via a vacuum-tight feedthrough. The diamond chip is illuminated with a blue LED and imaged onto a CMOS camera (Thorlabs, CS165MU/M) through an objective outside the cryostat (Mitutoyo, M Plan Apo, $50\times$, NA 0.55, WD \qty{13}{\milli\meter}). 

For optical excitation, we use a resonant \qty{619}{\nano\meter} laser (Toptica Photonics, TA-SHG pro), a green \qty{515}{\nano\meter} repump laser (Hübner Photonics, Cobolt 06-03-MLD515), and a supercontinuum white-light laser (NKT Photonics, SuperK Compact) filtered to \qtyrange{600}{700}{\nano\meter}. The resonant laser power is controlled by two acousto-optic modulators (AOMs; Gooch \& Housego, Fiber-Q) and a variable optical attenuator (VOA) in series, and its frequency is stabilized to a wavemeter (HighFinesse, WS8). An in-fiber 50/50 beam splitter combines the resonant laser and the white laser. After the combined fiber output is launched into free space, a dichroic mirror (Semrock, LM01-552-25) combines it with the green laser, and all lasers are focused onto the sample through the objective. 

Light collected from the device via the tapered fiber is routed by a flip mirror to either the spectrometer path or the PSB/ZPL path. In the spectrometer path, a \SI{600}{\nano\meter} LP filter (Thorlabs, FELH0600) filters out the green repump laser. The light entering the PSB/ZPL path is split into a PSB path and ZPL path by a dichroic mirror (Semrock, FF625-SDi01). Before reaching the single-photon detectors (Laser Components, COUNT-20C-FC/COUNT-10C-FC for PSB/ZPL), the PSB path is filtered with a \SI{630}{\nano\meter} tunable LP filter (Semrock, TLP01-628) and the ZPL path with a \SI{620}{\nano\meter} band-pass (BP) filter (Thorlabs, FBH620-10).

Strain voltages are generated by the DAC output of a real-time microcontroller (Jäger Messtechnik, ADwin Pro II), amplified $20\times$ by a voltage amplifier (Falco Systems, WMA-100A), and applied to the on-chip electrodes through a home-built current sense box. The sense box contains a \qty{500}{\kilo\ohm} series resistor between the amplifier and the chip, with resistive dividers on both sides that are read out by the ADwin. This reduces the voltage at the chip by a factor of \num{\sim 1.5} but allows us to monitor both the load voltage that reaches the chip and the leakage current during experiments. All strain voltages reported in the main text refer to the load voltage.

The experimental sequences are orchestrated by the ADwin. We control the setup and run the measurements with the Python 3 framework QMI \cite{raaQMIQuantumMeasurement2023}. 

\section{Filtering of PLE scans}
\label{sec:filtering}
During a resonant PLE scan, the emitter can ionize or undergo spectral jumps, causing discontinuous features in both the ZPL and PSB signals. For the linewidth data presented in Figs.~\refsub{fig:3}{b} and~\ref{fig:sup_linewidth}, we filter out such scans to obtain reliable measurements of the emitter linewidth.

First, we require the maximum PSB count rate to exceed the mean count rate by a set amount, and identify candidate emitter resonances as peaks in the PSB signal. Since ionization and spectral jumps lead to asymmetric peaks in the PSB, we reject peaks based on their asymmetry about the maximum. Scans containing more than one remaining peak are discarded, as these indicate spectral jumps. For the remaining scans, we fit the ZPL transmission signal with Eq.~\ref{eq:transmission} and reject the scan if the reduced chi-squared $\chi^2_\s{red}$ exceeds a set threshold, as a large $\chi^2_\s{red}$ indicates discontinuous features in the transmission dip. We additionally require the fitted coherent cooperativity to be well constrained, i.e., its fit uncertainty must be below a set threshold. Finally, we fit the PSB signal and apply the same $\chi^2_\s{red}$ criterion. Only scans passing all criteria are included in Figs.~\refsub{fig:3}{b} and~\ref{fig:sup_linewidth}. The exact threshold values for each dataset are provided in the publicly available data repository~\cite{4TU}.

Parts of the code used in the filtering algorithm were developed with the assistance of Claude Opus 5.5 (Anthropic). The authors specified the filtering criteria and verified the code by manually inspecting the included and excluded scans.

\section{Strained emitter linewidth}
\label{sec:linewidth}
\begin{figure*}[tp]
    \centering
    \includegraphics[width=\linewidth]{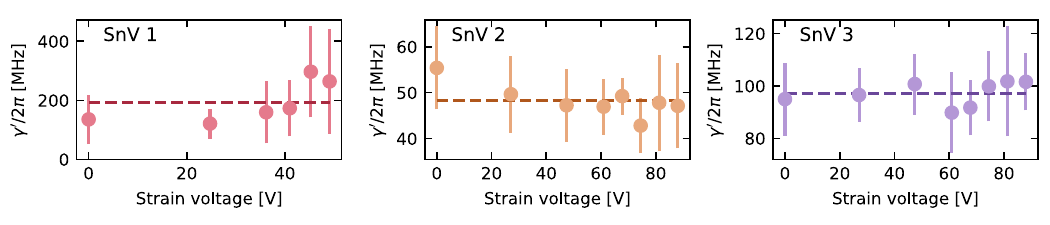}
\caption{
Strained emitter linewidths.
Purcell-broadened emitter linewidth $\gamma'/2\pi$ as a function of strain voltage, extracted from the same conditional strained-PLE sequences as in Fig.~\refsub{fig:4}{d}. Each point is the mean over repeated scans at that voltage, with error bars denoting their standard deviation. Dashed lines indicate the mean linewidth.
}
    \label{fig:sup_linewidth}
\end{figure*}
We present the Purcell-broadened emitter linewidth $\gamma'/2\pi$ as a function of strain voltage in Fig.~\ref{fig:sup_linewidth} for SnV~1, 2, and 3, obtained from the same conditional strained-PLE sequences as in Fig.~\ref{fig:4}. SnV~4 is not included, as its data consist of a single voltage ladder. Because the strain-tuning range is small compared to the cavity linewidth, we do not expect the Purcell broadening to vary with strain voltage. Within the measurement uncertainty, we observe no strain-induced linewidth broadening.

\section{Device and emitter parameters}
\label{sec:cav_em_params}
\begin{table*}[tp]
\caption{Design, room-temperature cavity, and device-emitter parameters of the four characterized SnV-device pairs.
Numbers in parentheses give the $1\sigma$ uncertainty in the last digit(s).}
\label{tab:params}
\renewcommand{\arraystretch}{1.2}
\setlength{\tabcolsep}{3.2pt}
\begin{tabular}{|c|c|c|c|c|c|c|}
\hline
\multicolumn{7}{|c|}{\textbf{Design Parameters}}\\ \hline
Parameter & Symbol & SnV 1 & SnV 2 & SnV 3 & SnV 4 & Method\\ \hline
Weak mirror cells & $M_W$            & 2 & 2 & 3 & 2 & Design\\
Device scaling [\%]    & $S_\mathrm{dev}$ & 98.5 & 97.5 & 96.5 & 98.5 & Design\\
Mode volume            & $Vn^3/\lambda^3$ & 1.18 & 1.18 & 1.18 & 1.18 & FDTD simulations\\ \hline
\multicolumn{7}{c}{}\\[-9pt] \hline
\multicolumn{7}{|c|}{\textbf{Room-Temperature Cavity Parameters}}\\ \hline
Resonant wavelength [nm]     & $\lambda_\mathrm{c}$      & 616.0(1) & 612.3(1) & 609.4(1) & 616.7(1) & Spectrum fit\\
Quality factor [$\times10^3$] & $Q$                       & 6.49(11) & 5.11(13) & 9.18(11) & 7.30(10) & Spectrum fit\\
Cavity decay rate [GHz]       & $\kappa/2\pi$ & 74.9(13) & 96(2) & 53.6(7) & 66.9(9) & $c/\lambda_\s{c} Q$\\
Expected coupling regime      & --                        & Overcoupled & Undercoupled & Undercoupled & Overcoupled & Fig.~\refsub{fig:2}{c}\\ \hline
\multicolumn{7}{c}{}\\[-9pt] \hline
\multicolumn{7}{|c|}{\textbf{Device-Emitter Parameters (5\,K)}}\\ \hline
Coherent cooperativity  & $C_\mathrm{coh}$ & 15(2) & 3.1(5) & 2.0(2) & 7(2) & Fig.~\refsub{fig:3}{b}\\
Emitter linewidth [MHz] & $\gamma/2\pi$    & 30(4) & 30(2) & 62(3) & 55(13) & Fig.~\refsub{fig:3}{b}\\
Cavity decay rate [GHz] & $\kappa/2\pi$    & 88(9) & 93(16) & 115(12) & 66(9) & See App.~\ref{sec:cav_em_params}\\
Coupling rate [GHz]     & $g/2\pi$         & 3.11(9) & 1.47(15) & 1.77(9) & 2.6(2) & $\sqrt{C_\mathrm{coh}\kappa\gamma/4}$\\
Strain susceptibility [$\s{MHz/V^2}$]   & $\alpha$              & $-1.315(8)$ & $-0.1194(18)$ & 0.533(5) & $-0.1(2)$ & Fig.~\refsub{fig:4}{d}\\ \hline
\end{tabular}
\end{table*}
Table~\ref{tab:params} summarizes the design, room-temperature cavity, and device-emitter parameters of the four characterized SnV-device pairs.

We conservatively set the uncertainty on $\lambda_\mathrm{c}$ to \SI{0.1}{nm} to account for spectrometer calibration. For SnV~1 and SnV~2, the cavity decay rate $\kappa$ at \SI{5}{K} is a free parameter in the fits of Fig.~\refsub{fig:3}{b}. For SnV~3 and SnV~4, the available data do not sufficiently constrain $\kappa$, so it is instead determined from cavity spectra and fixed in the fits: from the mean over multiple spectra for SnV~4, and from a single spectrum for SnV~3, with the fit error as uncertainty.

\clearpage
\bibliography{bibliography}

\end{document}